# FiberField: Adaptive information theory-guided neural fields for white matter microstructure

Adam M. Saunders*[a], Gaurav Rudravaram[a], Elyssa M. McMaster[a], Michael E. Kim[b], Trent Schwartz[a], Yimeng Dou[a], Lianrui Zuo[a], Adam W. Anderson[c-e], Bennett A. Landman[a-e]

[a]Department of Electrical and Computer Engineering, Vanderbilt University, Nashville, TN, USA; [b]Department of Computer Science, Vanderbilt University, Nashville, TN, USA; [c]Department of Biomedical Engineering, Vanderbilt University, Nashville, TN, USA; [d]Department of Radiology and Radiological Sciences, Vanderbilt University Medical Center, Nashville, TN, USA; [e]Vanderbilt University Institute of Imaging Science, Vanderbilt University Medical Center, Nashville, TN, USA

## ABSTRACT

Diffusion magnetic resonance imaging (MRI) allows for modeling and estimation of white matter microstructural properties allowing us to study biological variation related to age, neurodegeneration, and trauma. Most of these models provide voxel-level diffusion properties and/or fiber-level geometry, and typically fit each voxel independently, ignoring regional context. Instead, we introduce FiberField, a two-stage model that first estimates the number of fibers in a voxel and their directions and next estimates microstructural parameters for each of the fibers. FiberField uses a neural field to incorporate spatial context and fit multiple candidate models based on different numbers of fibers. Then, it uses the Bayesian information criterion to select the number of fibers in each voxel. FiberField estimates Standard Model parameters and fiber directions accurately in simulation (angular error: $3.0 \pm 3.9°$, intra-axonal diffusivity: $5.6 \times 10^{-4} \pm 5.6 \times 10^{-4}$ $mm^2/s$), and it resolves fiber crossings up to 10° smaller angular separation than MRtrix3’s fod2fixel, which uses a peak finding on fiber orientation distributions calculated from constrained spherical deconvolution. On acquired diffusion MRI from the Human Connectome Project, FiberField’s estimates of fiber-level properties show significantly more consistency along tracts than typical voxel-level estimates of the Standard Model within the intra-axonal compartment, though it was not significantly more consistent in the extra-axonal compartment. FiberField provides diffusivities per fiber instead of per voxel, and FiberField’s adaptive learning framework provides a self-supervised method for discriminating the number of fibers.

## 1. INTRODUCTION

Diffusion magnetic resonance imaging (MRI) is sensitive to the random thermal motion of water molecules, allowing us to probe micron-level microstructure in the brain (Novikov et al., 2019). In the white matter fibers of the brain where diffusion is highly restricted and anisotropic, diffusion MRI can provide useful models for changes that occur in development, aging, and neurodegenerative conditions (Jeurissen et al., 2019). White matter fiber modeling can be done by tracing streamlines through a process known as tractography. Typically, this process involves two steps. The first is an estimation of a microstructural model that describes local fiber orientation in a voxel. Then, these estimated orientations are used for algorithmic tracking of streamlines across voxels by selecting directions between voxels with coherent fiber directions.

There are many existing microstructural models to describe brain tissue. Some models are non-parametric, providing a convenient set of basis functions to describe the diffusion signal in a voxel; representative examples include diffusion tensor imaging and diffusion kurtosis imaging (Jensen et al., 2005). Other models involve estimating a spherical fiber orientation distribution (FOD), such as constrained spherical deconvolution (CSD) (Tournier et al., 2007) or fiber orientation estimated using continuous axially symmetric tensors (FORECAST) (Anderson, 2005). Additionally, there are multi-compartment models that rely on a model for tissue structure, such as the ball-and-stick model (Behrens et al., 2003) and neurite orientation dispersion and density imaging (NODDI) (Zhang et al., 2012). One such model, the Standard Model of diffusion MRI, generalizes many multi-compartment models into one framework that includes an intra-axonal compartment and an extra-axonal compartment convolved with an FOD along with an optional free water diffusion compartment (Coelho et al., 2022).

*adam.m.saunders@vanderbilt.edu

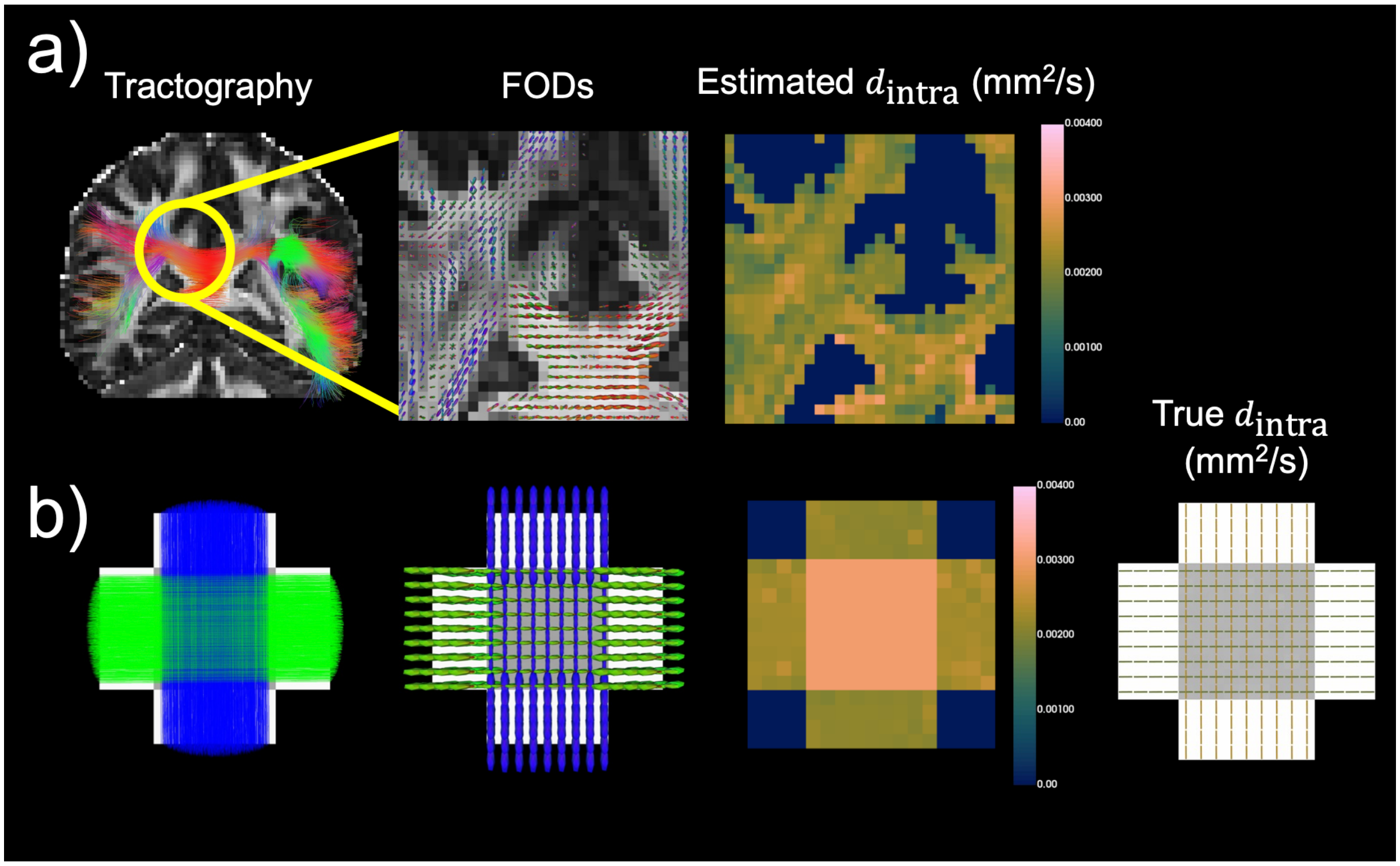

Figure 1. Traditional microstructural models for white matter in the brain rely on voxel-level mapping of diffusion properties, such as intra-axonal diffusivity from the Standard Model (a). However, fiber properties may differ in a voxel with fiber crossings, and Standard Model fitting can overestimate the intra-axonal diffusivity in crossings on simulated diffusion MRI (b).

A complicating factor in white matter fiber modeling is the presence of multiple crossing fibers in a voxel. Jeurissen et al. estimated that crossing fibers occur in 60-90% of voxels (2013). These crossings can decrease the sensitivity and specificity of microstructural models, as well as for downstream processes like tractography. For example, diffusion tensor imaging demonstrates artificially decreased fractional anisotropy in the presence of crossings (Figley et al., 2022). Tractography generated from tensors systematically underestimates brain coverage (Farquharson et al., 2013). Even higher-order microstructural models such as FODs generated from CSD are limited in the angular separation they can resolve. State-of-the-art FOD models cannot distinguish fibers with less than about 40° separation at clinically achievable signal-to-noise ratio (SNR) (Canales-Rodríguez et al., 2019).

While microstructural modeling and tractography are often performed independently, they are fundamentally interconnected processes due to the presence of crossing fibers. In fact, crossing fibers can lead to inaccurate parameter estimates (Fig. 1). Several methods perform fiber-level modeling within each voxel. For example, convex optimization modeling for microstructure-informed tractography (COMMIT) uses a candidate tractogram to map microstructural properties back onto fibers (Daducci et al., 2015b). A few methods focus on modeling fiber elements or fixels within a voxel. MRtrix3’s fod2fixel performs a weighted peak finding on FODs calculated from CSD, mapping FOD metrics such as apparent fiber density (AFD) or fiber dispersion onto each fixel (Raffelt et al., 2012). Rafipoor et al. introduced white matter hierarchical modeling (WHIM), which uses a hierarchical ball-and-stick model on population and subject level to both create fixel templates. After aligning new subjects to the fixel template, WHIM uses likelihood ratios to select between the number of fibers in a voxel (Rafipoor et al., 2025). Our previous work, DeepFixel, introduces a deep learning model that transforms FODs to a mixture of Bingham distributions for improved peak finding for fixel estimation (Saunders et al., 2026a). Fixels estimated from any model can be used in fixel-based analysis, a framework for statistical analysis of fiber-level differences between populations that relies on registering fibers into a common spatial template (Dhollander et al., 2021).

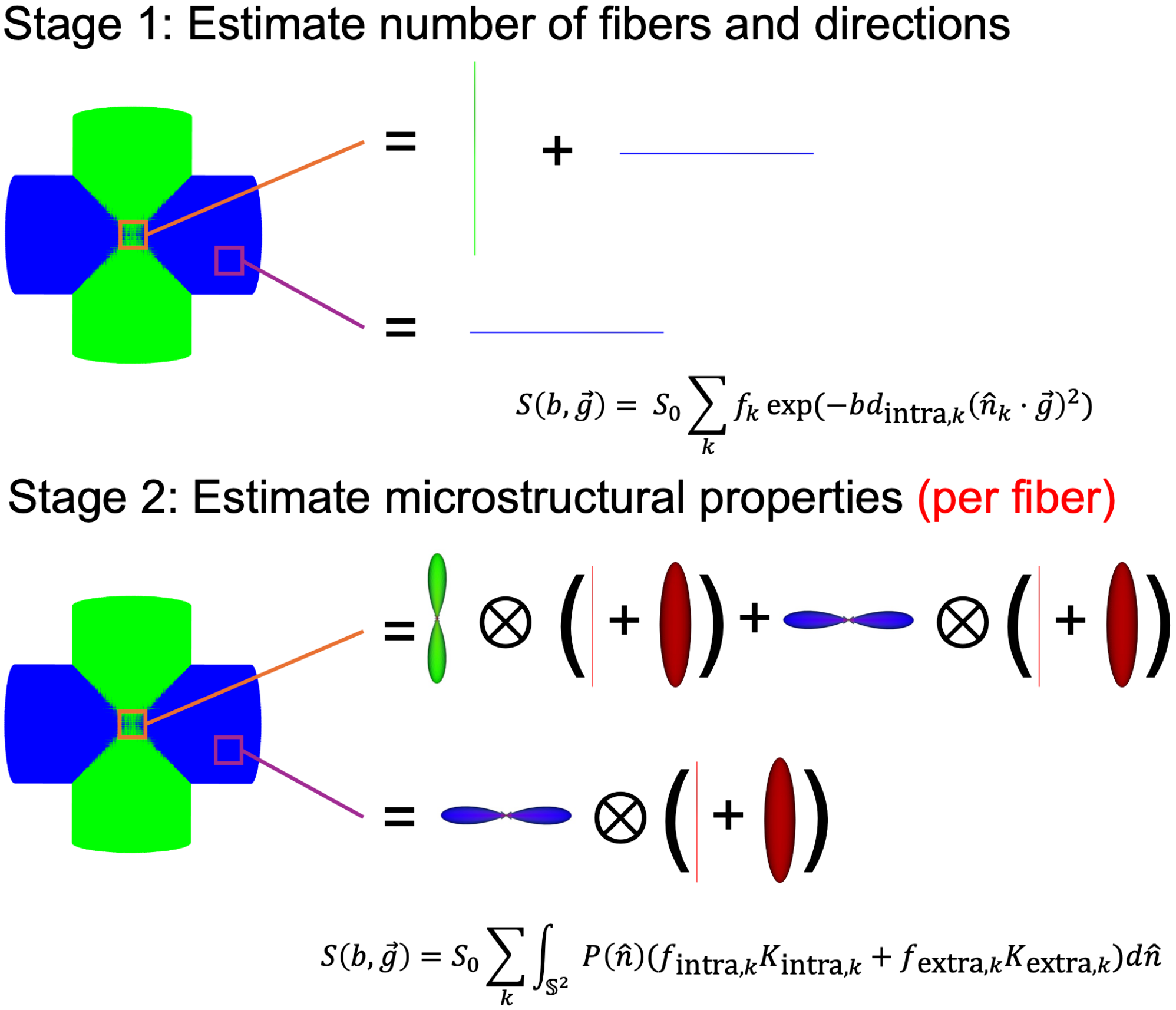

Figure 2. Fitting microstructural models in diffusion MRI can be ill-conditioned without prior constraints, leading to multiple valid solutions (Jelescu et al. 2015). Inspired by Novikov et al. (2018), we model fiber-level modeling as a two-stage process to fit fewer parameters at a time, and we expand this modeling to provide metrics per fiber instead of per voxel. We first estimate the number of fibers and their directions in each voxel (Stage 1), and then we fit the full set of Standard Model microstructural parameters for each fiber from these directions (Stage 2). Intra- and extra-axonal diffusion compartments are shown in red.

Depending on the complexity of the model and number of parameters, fitting a microstructural model to an acquired diffusion signal can be difficult. Multicompartment models may involve numerical integration and degenerate cases that make the optimization landscape unstable (Jelescu et al., 2016). To mitigate these challenges, model-fitting complexity can be reduced through simplified parametrizations or approximations. Accelerated microstructural imaging via convex optimization (AMICO) is a linearization framework that reduces complex multi-compartment models like NODDI into a linear system of equations (Daducci et al., 2015a). Deep learning allows for approximations of the optimization process, for example with FOD estimation from ball-and-stick models (Koppers and Merhof, 2016), CSD (Yao et al., 2024), and other basis functions like simple harmonic oscillator reconstruction or SHORE (Nath et al., 2019). A particular advantage of deep learning methods is that they can incorporate prior knowledge to optimize on limited data, e.g. fitting free water fraction on single shell data that would otherwise be ill-posed (Yao et al., 2025) or fitting models like NODDI with fewer angular samples (Gibbons et al., 2019). However, the training distribution must be well-matched to the intended distribution for inference to be stable and trustworthy. Hendriks et al. introduced neural fields for fitting microstructural models, both for multi-shell multi-tissue CSD (2025b) and for the Standard Model (2025a). In this formulation, neural fields (also called implicit neural representations) approximate the function $f: \mathbb{R}^3 \rightarrow \mathbb{R}^p$ that maps coordinates to microstructural parameters. Then, one can calculate a loss based on the signal estimated from these parameters $\hat{S}$ and the observed signal $S_{\text{obs}}$. An advantage of neural fields is their ability to be evaluated at any point in the coordinate space (not limited to the discretization used during training), as well as their bias toward continuous and spatially smooth parameters.

This paper aims to address two problems in microstructural modeling. First, many microstructural models such as NODDI and the Standard Model describe diffusion properties per voxel instead of per fiber. Second, model fitting can be complex and unstable due to degeneracies and lack of spatial consistency across voxels. We aim to create a novel optimization framework that allows us to map microstructural parameters onto each fiber instead of each voxel and incorporate spatial context (Fig. 2). Instead of introducing a new microstructural model, in this work we choose to approach crossing fibers as a model selection problem using information theory. We introduce a two-stage neural field called FiberField that allows for adaptive modeling based on the number of white matter fibers and reduces the complexity of optimization by separately estimating fiber orientations from diffusion properties. First, we choose the number and directions of fibers, and second, we estimate the diffusion properties of each fiber. We apply this model to estimate Standard Model parameters per fiber instead of per voxel. A previous version of FiberField used a one-stage model and only had a limited validation in vivo on one subject (Saunders et al., 2026b). In this work, we move a two-stage framework with an information theory-guided model selection that allows for more stable Standard Model estimation, and we perform a larger validation in vivo. While we chose to focus on the Standard Model, in practice, this modeling framework could be used with any set of microstructural parameters. FiberField address the two highlighted issues by modeling fiber-level diffusion properties and using a neural field for spatial consistency.

# 2. METHODS

## 2.1 Theory

Fitting microstructural models such as the Standard Model can have degeneracies with multiple biologically plausible solutions (Jelescu et al., 2016). The Standard Model Imaging (SMI) toolbox uses rotational invariants of the spherical harmonic signal to first estimate scalar parameters and then estimate the FOD to help with fitting (Coelho et al., 2022; Reisert et al., 2017). Inspired by Coelho’s and Reisert’s work, we design FiberField to model a fiber-specific Standard Model with a two-stage fitting as well – first, we estimate the number of fibers and their directions using a stick model. Then, we estimate a fiber-specific FOD and full multi-compartment microstructural parameters based on the directions and numbers of fibers from the stick model. As in Hendriks et al., we use a neural field as the optimizer for both models (Hendriks et al., 2025a, 2025b).

The first stage for estimating the number of fiber and their directions uses a stick model, where the diffusion signal $S$ at a b-value $b$ and gradient direction $\vec{g}$ is

$$S(b, \vec{g}) = S_0 \sum_{k=1}^{K} f_k \exp(-b d_{\text{intra,k}} (\vec{n}_k \cdot \vec{g})^2), \tag{1}$$

where the signal with no diffusion gradient is $S_0$, the $k^{\text{th}}$ fiber has diffusivity $d_{\text{intra,k}}$, direction $\vec{n}_k$, and volume fraction $f_k$.

The first stage of the model estimates parameters for a set of candidate models based on the number of fibers. To do this, we optimize the likelihood across all of the candidate models:

$$\arg\max_{\theta} P(S_{\text{obs}} | \theta) = \arg\max_{\theta} \prod_{k=1}^{K} P(S_{\text{obs}} | \theta_k, M_k), \tag{2}$$

where $S_{\text{obs}}$ is the observed signal, $\theta_k$ is the set of microstructural parameters for a model $M_k$ that has $k$ fibers. Here, $P(S_{\text{obs}} | \theta_k, M_k)$ is the likelihood of each model $M_k$. If we assume that the residuals are normal, independent and identically distributed (i.i.d.), then maximizing Eq. 2 is equivalent to minimizing the loss

$$\mathcal{L} = \sum_{k=1}^{K} \left\| S_{\text{obs}} - \hat{S}_k \right\|^2, \tag{3}$$

i.e., the total sum of squared errors across the candidate models. During training, the first stage predicts parameters for each of the candidate models. At inference, we want to select the most appropriate model based on the number of fibers from the set of candidate models. If we select the model with the lowest error, we will almost always select the model with the greatest number of parameters (that is, the maximum number of fibers). Instead, we want to penalize models with more parameters $p_k$. The Bayesian information criterion (Schwarz, 1978) and Akaike information criterion (Akaike, 1974) provide criteria for minimization that encourage model fit while penalizing models with more parameters. The Bayesian information criterion (BIC) is defined as

$$\mathrm{BIC}_k = p_k \log N - 2 \log L_k \,. \tag{4}$$

with $\log L_k$ as the log likelihood of the model and $N$ as the number of diffusion-weighted volumes. The number of parameters $p_k$ is equivalent to the number of microstructural parameters estimated in each voxel. Because the residuals are normal and i.i.d., the log likelihood is (up to a constant across all models $M_k$)

$$\log L_k = -\frac{\mathrm{SSE}_k}{2\sigma^2}, \tag{5}$$

where $\sigma$ is a tunable parameter describing the noise level and model fit, and $\mathrm{SSE}_k$ is the sum of squared errors across all gradient directions for model $M_k$. Here, we chose to use BIC for model selection. At inference, we choose the model that has the lowest BIC (Fig. 3). This is similar to how Rafipoor et al. selected the number of fibers within a voxel (2025).

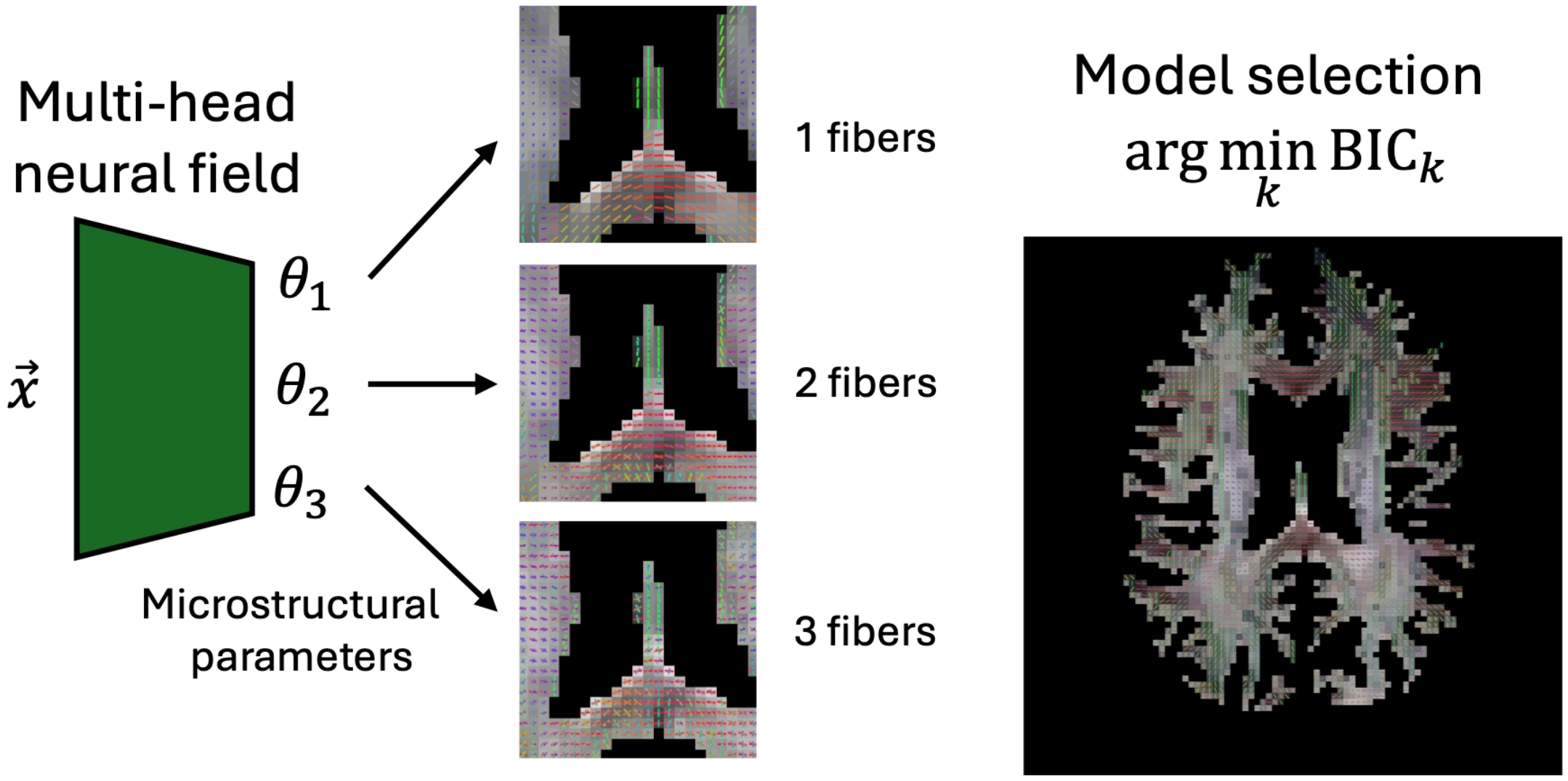

Figure 3. We introduce an information theoretic model selection loss that allows for optimizing multiple candidate models at once, used in our stage 1 neural field for estimating the number of fibers in a voxel. The neural field has multiple heads that each predict a set of microstructural parameters with different numbers of fibers ($\theta_k$ for $k = 1,2,3$). We train using MSE loss. At inference, we select the number of fibers by minimizing the Bayesian information criterion, which is equivalent to maximizing the product of likelihoods of the models $M_k$ along with a prior that downweights models with more parameters.

After running inference on the first stage, we have determined the number of fibers and their directions in each voxel. We then use this information to initialize the second stage, where we fit full Standard Model parameters for each fiber. During this stage, we freeze the number of fibers and their directions. The signal for the multi-fiber Standard Model is

$$S(b, \vec{g}) = S_0 \sum_{k=1}^{K} \int_{\mathbb{S}^2} P^k(\hat{n}) C^k(b, \vec{g} \cdot \hat{n}) d\hat{n} \,, \tag{6}$$

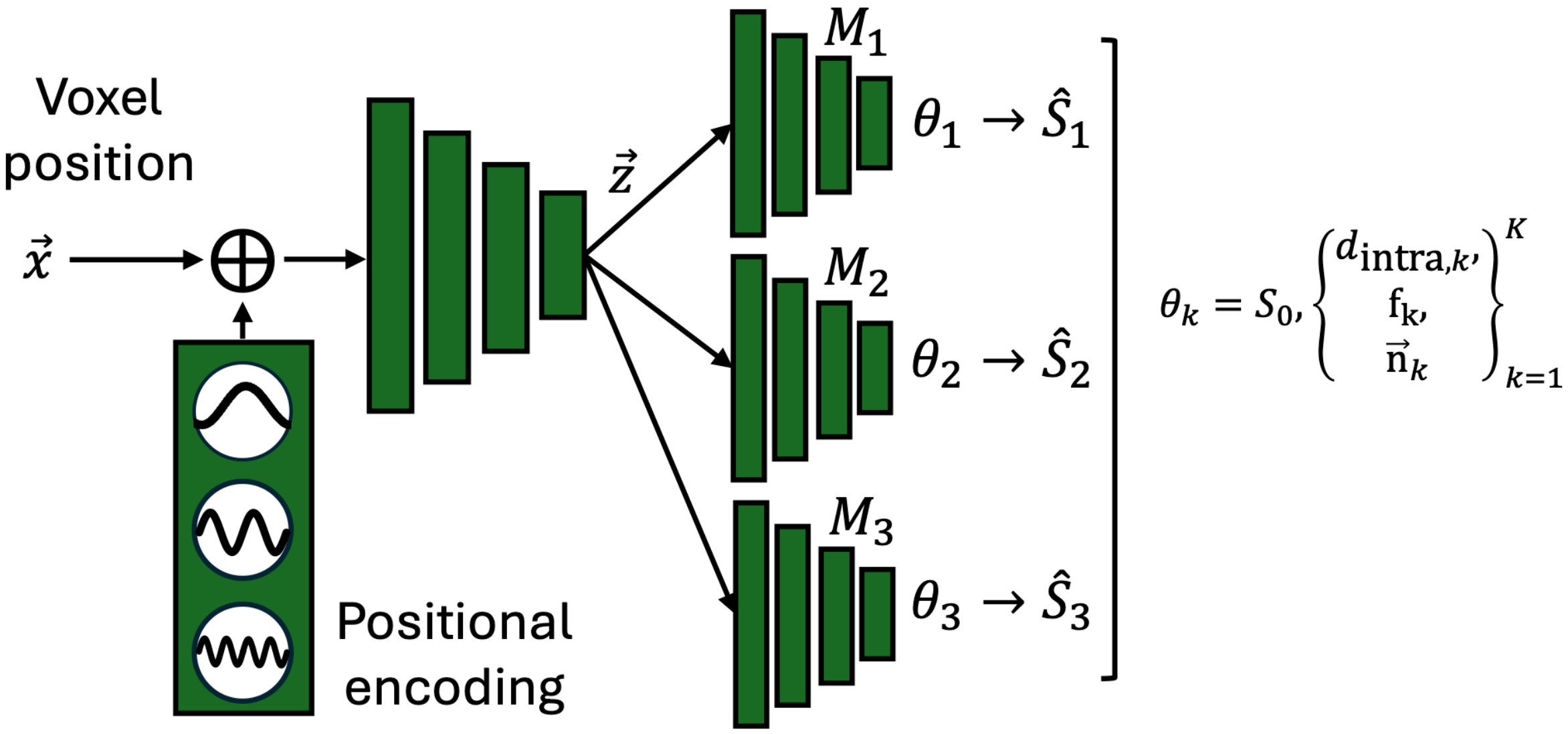

Figure 4. The first stage multi-head neural field predicts multiple models $M_1, M_2$, and $M_3$ based on the number of fibers in each voxel. The input is a voxel position added to a positional encoding that represents coordinates using high frequency sinusoids. A shallow MLP predicts a latent variable $\vec{z}$, which is then passed into the three separate heads that predict a set of microstructural parameters. From these parameters, we can calculate the predicted diffusion signal $\hat{S}_k$.

where $P^k(\hat{n})$ is a fiber orientation distribution (FOD) describing the dispersion of the $k^{\text{th}}$ fiber, and $C^k(b, \vec{g} \cdot \hat{n})$ is a kernel describing the $k^{\text{th}}$ fiber. We integrate over the surface of the unit sphere $\mathbb{S}^2$. The kernel is typically a multi-compartment model that consists of an intra-axonal fraction modeled by a stick with diffusivity $d_{\text{intra,k}}$, and extra-axonal fraction modeled by a prolate tensor with parallel and perpendicular diffusivities $d_{\text{extra,k}}^{||}$ and $d_{\text{extra}}^{\perp}$, and sometimes a free water fraction modeled by isotropic diffusion. We choose to ignore the free water fraction here; free water estimates from Standard Model fitting can have moderately high coefficients of variation even with optimized multi-dimensional diffusion acquisitions (Coelho et al., 2022). Rather than modeling an unconstrained FOD, we constrained each fiber’s FOD to be a stick (that is, a spherical Dirac delta function) to reduce the number of free parameters.

## 2.2 FiberField model

For the first stage, we use a multi-head neural field where each head predicts parameters for a different number of fibers (Fig. 4). We predict parameters for $k = \{1,2,3\}$. The input to the model is the voxel coordinates normalized to the range $[-1,1]$ summed with a positional encoding $p(\vec{x}) = [\cos(2\pi A\vec{x}), \sin(2\pi A\vec{x})]$ where $A$ is a $n_p \times 3$ matrix with normally distributed values of standard deviation $s$. We compute a latent variable $z$ of size $n_h$ using a shallow multilayer perceptron with 4 layers. Here, $n_p$ is 5000, $s$ is 4, and $n_h$ is 2048, following Hendriks et al. (2025a). We predict each parameter using another shallow 4-layer multilayer perceptron of size $n_h$ to predict each parameter. We normalize each parameter to ranges described in Table 1. The second stage uses a single-head neural field since we only need to predict one set of parameters. All volume fractions are normalized so they sum to 1 over all compartments, and the directions for the intra- and extra-axonal compartments are necessarily the same.

Table 1. Parameter normalization ranges for FiberField

| Name | Range | Stage |
| --- | --- | --- |
| $\boldsymbol{S_o}$ | $[0, \infty)$ | Both |
| $\boldsymbol{d}_{\text{intra}}$ ($\text{mm}^2/\text{s}$) | $[0,0.004]$ | Both |
| $\boldsymbol{f}_{\text{intra}}$ | $[0,1]$ | Both |
| $\boldsymbol{d}_{\text{extra}}^{\perp}$ ($\text{mm}^2/\text{s}$) | $[0,0.0015]$ | 2 |
| $\boldsymbol{d}_{\text{extra}}^{\Vert}$ ($\text{mm}^2/\text{s}$) | $[d_{\text{extra}}^{\perp}, 0.004]$ | 2 |
| $\boldsymbol{f}_{\text{extra}}$ | $[\mathbf{0}, \mathbf{1}]$ | 2 |

For training the model, we use the Adam optimizer (Kingma and Ba, 2017) with a learning rate of $10^{-4}$, and we train each stage for 500 epochs. There is no validation set or concern for data leakage since training is self-supervised. Our code is available in open source at https://github.com/MASILab/FiberField.

### 2.3 Simulations and data

Since ground-truth phantom data with fiber directions and volume fractions is difficult to acquire, we choose to simulate diffusion MRI signals from synthetic fiber phantoms using Fiberfox, a diffusion MRI simulator available in open source (Neher et al., 2014). We simulated fibers using acquisition parameters from the Human Connectome Project (Sotiropoulos et al., 2013), which was a multi-shell acquisition with 270 volumes at $b = 1000$, $b = 2000$, and $b = 3000$ $\text{s/mm}^2$ and 18 volumes at $b = 0$ $\text{s/mm}^2$. We simulated 2 bundles at various crossings from 5° to 90° with Rician noise at a signal-to-noise ratio (SNR) of 60. We used the Standard Model as the multi-compartment model for simulating the signal, with parameters for each bundle in Table 2.

For demonstrating FiberField on in vivo data, we applied it to 10 acquisitions from the Human Connectome Project (Van Essen et al., 2013). This dataset is also publicly available. For all acquisitions, we used parcellations from Freesurfer to create white matter masks (Fischl, 2012).

We tuned the parameter $\sigma^2$ by applying the TractSeg algorithm to segment 72 white matter bundles in each brain from the HCP data (Wasserthal et al., 2018) and optimizing balanced accuracy based on the number of predicted fibers in the corpus callosum segmentation (1 fiber) and the intersection between the corpus callosum, superior longitudinal fasciculus, and corticospinal tract (>1 fiber). Through this optimization, we selected $\sigma^2 = 0.28$ for all acquisitions. We then empirically chose $\sigma^2 = 0.2$ for the simulation data due to the higher SNR.

We compared to four baselines: fod2fixel from MRtrix3 (Raffelt et al., 2012), Standard Model fitting from the SMI Toolbox (Coelho et al., 2022), Standard Model fitting from Hendriks et al.’s neural field (2025a), and ball-and-stick modeling with FSL’s WHIM (Rafipoor et al., 2025). MRtrix3’s fod2fixel provides fiber numbers and directions but no parameters that are directly comparable to those from FiberField (except for apparent fiber density, which is proportional to total fiber volume fraction). On the other hand, typical Standard Model from the SMI Toolbox and Hendriks et al. provide FODs and not discrete fixels. For comparison to FiberField, we use fod2fixel on the FOD estimated by the Standard Model for these two methods. WHIM requires a subject-level fixel template. For the simulation data, we ran one iteration of the subject-level ball-and-stick model fitting since there is no template available. For in vivo data, we nonlinearly registered subjects to the of the Oxford Multimodal Template using a T1-weighted and diffusion-weighted MRI (Arthofer et al., 2024). We registered the images using FSL’s multimodal registration framework (MMORF) (Lange et al., 2024). The SMI Toolbox, Hendriks et al.’s neural field, and WHIM only provide voxel-level diffusivity estimates, so we use the same value of diffusivities for all fibers.

For evaluating FiberField in simulation, we matched the estimated fibers independently in each voxel to ground truth by matching the closest matching fibers to ground truth, within a 45° cone. We compared angular difference/error, fiber sensitivity and precision, and root mean square error (RMSE) for parameter estimates in simulation. Fiber sensitivity was the number of fibers correctly identified by the method divided by the true number of fibers in the ground truth, while fiber precision was the number of ground truth fibers correctly identified divided by the total number of fibers the method estimated. Sensitivity and precision were averaged over the crossing region only. For comparison on in vivo data, we separated the fixels based on corresponding bundles. First, we used TractSeg to create tractograms for 72 bundles (Wasserthal et al., 2018). In order to separate the fixels onto their corresponding bundles, we mapped the tract density onto each of the fixels for two intersecting bundles, the corpus callosum and the corticospinal tract (Calamante et al., 2010). We thresholded fixel masks for each bundle at 5% of the maximum number of streamlines in a voxel, allowing us to separate and visualize fixels belonging to each bundle.

Table 2. Microstructural parameters used for simulating crossing fibers using two bundles.

| Parameter name | Value for bundle 1 | Value for bundle 2 | Value for entire voxel |
| --- | --- | --- | --- |
| $d_{\text{intra}}$ ($\text{mm}^2/\text{s}$) | 0.0018 | 0.0024 | N/A |
| $d_{\text{extra}}^{\parallel}$ ($\text{mm}^2/\text{s}$) | 0.0012 | 0.0015 | N/A |
| $d_{\text{extra}}^{\perp}$ ($\text{mm}^2/\text{s}$) | 0.0004 | 0.0007 | N/A |
| $d_{\text{FW}}$ ($\text{mm}^2/\text{s}$) | N/A | N/A | 0.003 |
| $f_{\text{intra}}$ | 0.425 | 0.425 | N/A |
| $f_{\text{extra}}$ | 0.05 | 0.05 | N/A |
| $f_{\text{FW}}$ | N/A | N/A | 0.05 |

Table 3. Average simulation errors across all angular separations. Arrows indicate whether higher/lower is better.

| Method | Angular error (°, ↓) | RMSE for $d_{\text{intra}}$ ($mm^2/s$, ↓) | RMSE for $d_{\text{extra}}^{\vert\vert}$ ($mm^2/s$, ↓) | RMSE for $d_{\text{extra}}^{\perp}$ ($mm^2/s$, ↓) | RMSE for $f_{\text{intra}}$ (↓) | Fiber sensitivity (↑) | Fiber precision (↑) |
| --- | --- | --- | --- | --- | --- | --- | --- |
| fod2fixel | 3.8 ± 4.4 | N/A | N/A | N/A | N/A | 0.82 ± 0.23 | 0.99 ± 0.03 |
| SMI Toolbox | 4.5 ± 4.9 | $9.1 \times 10^{-4} \pm 5.0 \times 10^{-4}$ | $\mathbf{8.6 \times 10^{-4} \pm 3.5 \times 10^{-4}}$ | $2.9 \times 10^{-4} \pm 1.1 \times 10^{-4}$ | 0.20 ± 0.16 | 0.81 ± 0.24 | 0.99 ± 0.05 |
| Hendriks et al. | 9.3 ± 7.0 | $10.7 \times 10^{-4} \pm 3.3 \times 10^{-4}$ | $12.2 \times 10^{-4} \pm 0.8 \times 10^{-4}$ | $3.3 \times 10^{-4} \pm 0.6 \times 10^{-4}$ | 0.39 ± 0.17 | 0.65 ± 0.22 | 1.00 ± 0.01 |
| WHIM | **2.3 ± 1.5** | $\mathbf{3.6 \times 10^{-4} \pm 2.2 \times 10^{-4}}$ | N/A | N/A | **0.11 ± 0.10** | **0.97 ± 0.10** | 0.90 ± 0.08 |
| FiberField | 3.0 ± 3.9 | $5.6 \times 10^{-4} \pm 5.6 \times 10^{-4}$ | $12.3 \times 10^{-4} \pm 1.7 \times 10^{-4}$ | $\mathbf{2.7 \times 10^{-4} \pm 0.5 \times 10^{-4}}$ | 0.14 ± 0.18 | 0.83 ± 0.23 | **1.00 ± 0.00** |

For evaluating consistency among the bundles, we calculated the standard deviation of the microstructural parameter values across the fixels in each bundle. We calculated the log ratio of the standard deviation from FiberField to the standard deviation from SMI Toolbox. Using the log ratio accounts for variability present in each bundle since some bundles will have more variability than others. Then, we fit a mixed effects model with a fixed effect for the log ratio and a random effect for each subject. We calculated a p-value ($\alpha = 0.05$) using Wald’s test on the intercept with Bonferroni multiple comparisons correction across the microstructural parameters. We also ran a parameter sweep on $\sigma^2$ to investigate how this value affects the number of fibers in each voxel.

# 3. RESULTS

## 3.1 Simulations

First, we ran all methods on simulated fiber crossings at various angles (Fig. 5). All methods except WHIM do not consistently resolve two fibers at a 30° crossing. Looking at the methods that estimate diffusivities, FiberField estimates more accurate diffusivities for both bundles. All other methods (SMI Toolbox, Hendriks et al.’s neural field, and WHIM) estimate a single diffusivity per voxel instead of per fiber. The SMI Toolbox demonstrates a bias toward higher diffusivities at higher angular separations within crossings, while Hendriks et al’s neural field predicts higher diffusivities overall. WHIM estimates the average diffusivity within crossings. On the other hand, FiberField is able to estimate different diffusivites for the individual bundles. WHIM detects crossings at lower angular separations than the other methods.

FiberField is also more sensitive to fibers at lower crossing angles than fod2fixel (Fig. 6). However, this sensitivity is highly dependent on the value of $\sigma^2$. The microstructural parameter estimates are significantly more accurate with FiberField for intra-axonal diffusivity, and the intra-axonal volume fraction above 35º angular separation ($p < 0.05$ compare to all models using paired $t$-tests with false discovery rate correction). However, the SMI Toolbox and WHIM estimate extra-axonal parallel and perpendicular diffusivities more accurately. Lower values of $\sigma^2$ result in increased fiber sensitivity down to $\sigma^2 = 0.05$, where FiberField predicts multiple fibers in single-fiber voxels. WHIM is more accurate than all other methods including FiberField for the microstructural parameters that it provides after matching to ground truth, and WHIM is more sensitive to smaller angular separations. However, the precision is lower than other methods, indicating that fibers are identified where there are none. FiberField’s precision is significantly higher at all angles. Table 3 provides a summary of the errors averaged across all angular separations.

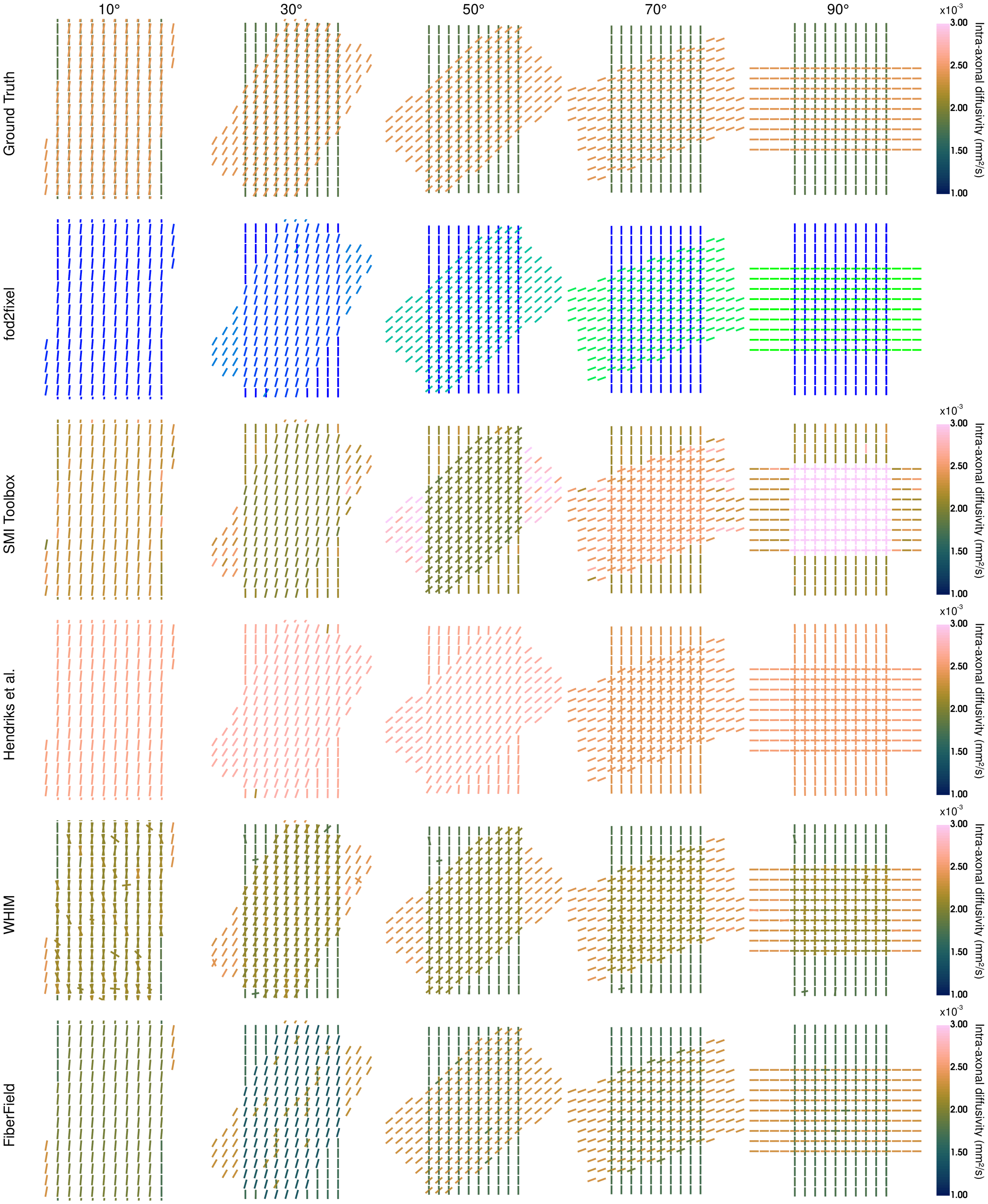

Figure 5. On diffusion MRI data simulated from FiberFox, FiberField accurately resolves diffusivities from crossing fibers. SMI Toolbox and Hendriks et al.'s method both overestimates diffusivities compared to ground truth. WHIM provides better resolution of smaller crossings than FiberField but only models a diffusivity per voxel instead of per fiber, predicting the average diffusivity in fiber crossings. Note that fod2fixel provides directions with no estimate of diffusivities.

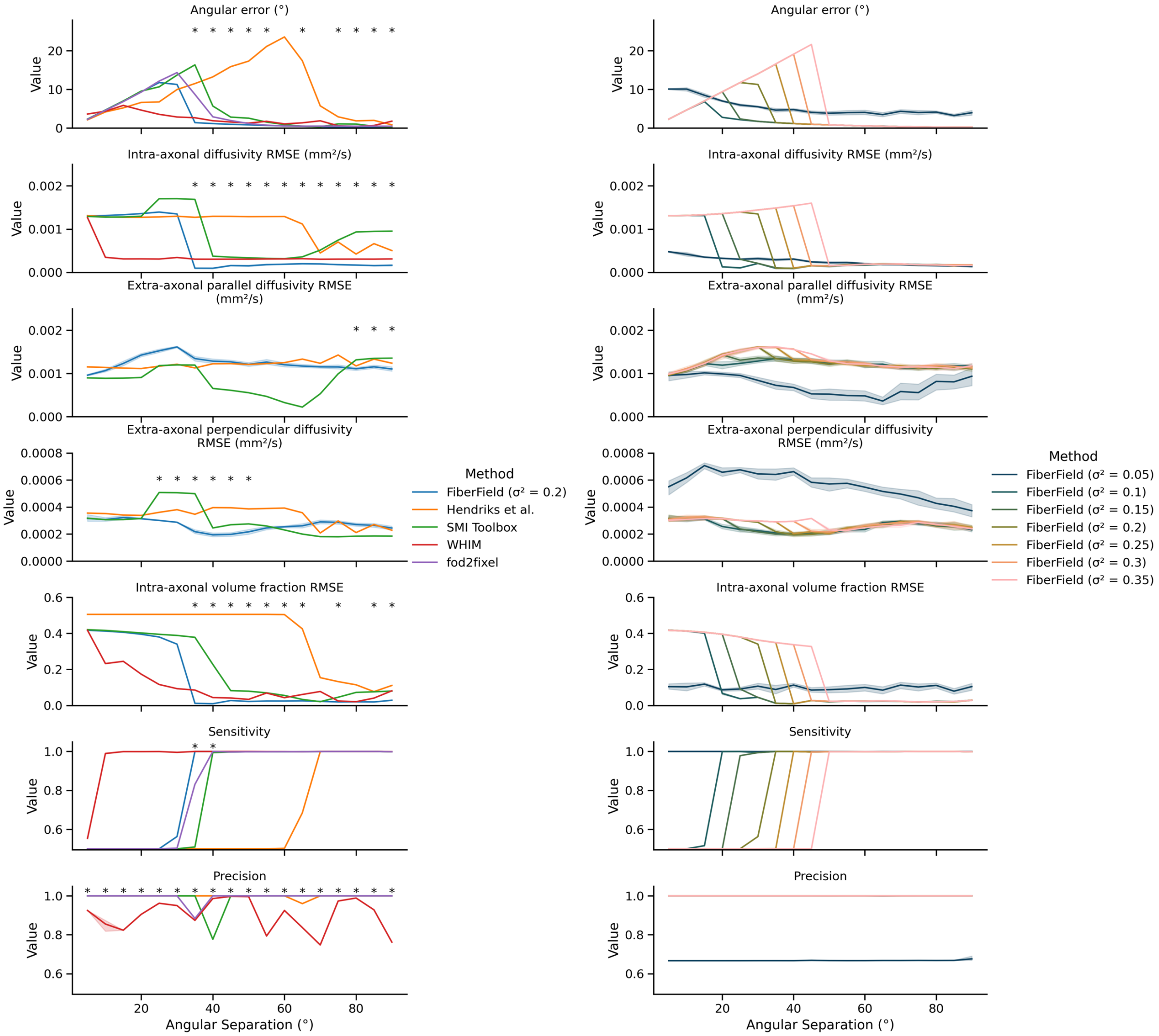

Figure 6. In simulation, FiberField is able to accurately predict the number of fibers and peak fiber directions. The microstructural parameters estimated from FiberField are significantly more accurate all models for intra-axonal volume fraction and intra-axonal diffusivities above 35º angular separation. FiberField fiber precision is significantly higher than all methods. The extra-axonal diffusivites are more accurate using WHIM. WHIM’s metrics are more accurate, but its precision is low, indicating false positives that were not matched to ground truth. (*: $p < 0.05$ for all baselines, paired $t$-test with false discovery rate correction).

## 3.2 In vivo

We split the fixels into their corresponding bundles estimated using TractSeg. Similar to the simulations, the SMI Toolbox and Hendriks et al.’s neural field estimated larger intra-axonal diffusivities and volume fractions, while FiberField estimated larger extra-axonal diffusivities and volume fractions (Fig. 7). The directions of the fibers are smoother along the direction of the bundles using FiberField. The values of the microstructural parameters are also more spatially smooth for FiberField, especially the intra-axonal volume fraction. Hendriks et al.’s neural field also had smooth estimates for the parameters. The fixels estimated by WHIM were sparse, due to the lower spatial resolution of the fixel template used.

We ran a mixed-effects model on the log ratio of the standard deviation within each bundle to compare FiberField with the SMI Toolbox. All metrics (intra-axonal volume fraction, intra-axonal diffusivity, extra-axonal parallel diffusivity and extra-axonal perpendicular diffusivity) were significantly different ($p < 0.05$ with Bonferroni multiple comparisons correction). Looking at the log ratio, the standard deviation was lower for FiberField in the intra-axonal volume fraction and diffusivity, while the standard deviation was lower for SMI in the extra-axonal diffusivities. Therefore, the intra-axonal compartments were more consistent with FiberField, while the extra-axonal compartments were more consistent with the SMI Toolbox.

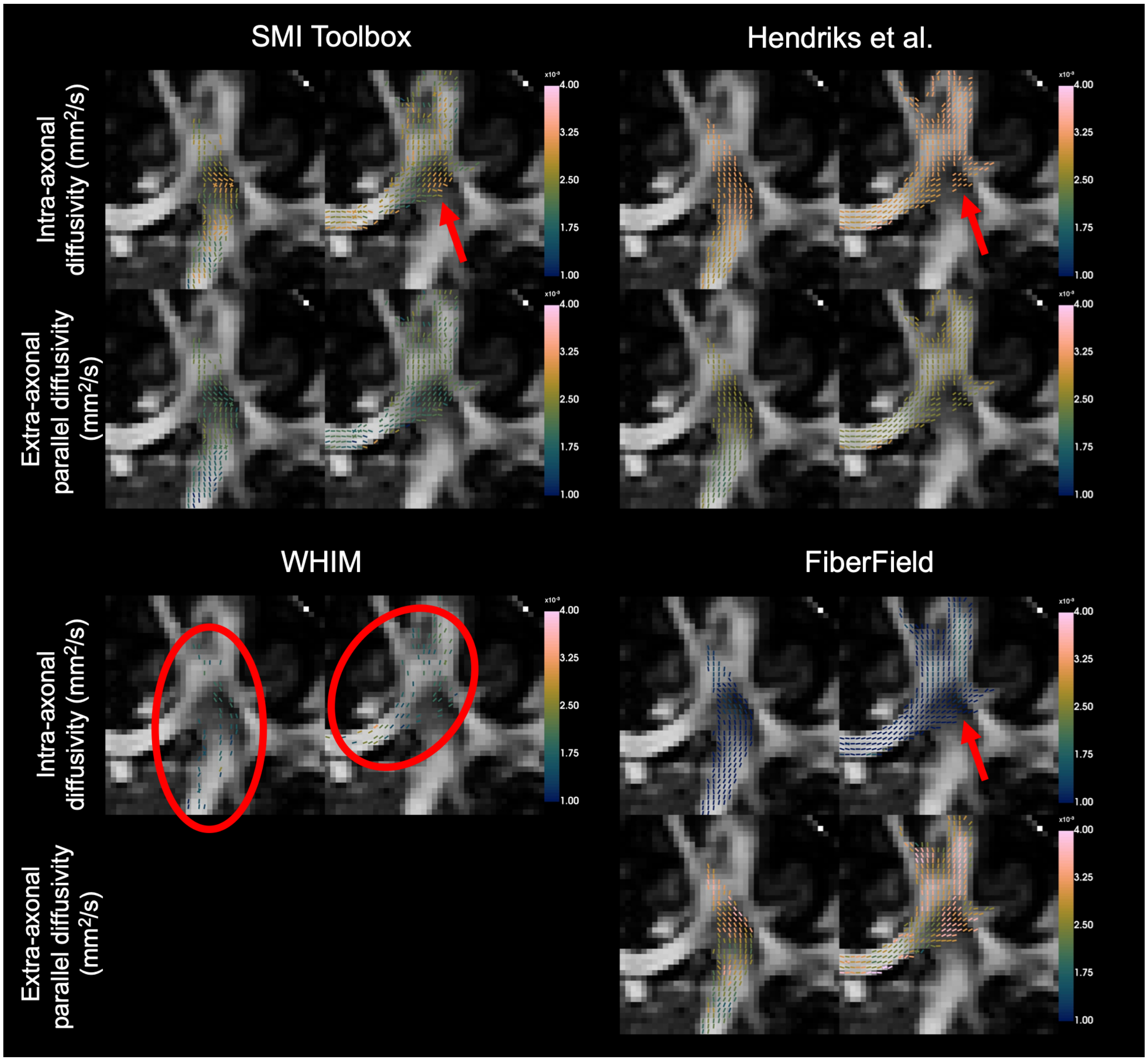

Figure 7. Matching fixels to the corticospinal tract (left columns) and corpus callosum (right columns) in these sagittal views, we see that FiberField estimates fixel directions and parameter values that are more spatially smooth across the fiber, especially the intra-axonal volume fraction (see red arrows). FiberField estimates a higher extra-axonal volume fraction and diffusivities relative to Standard Model fitting from the SMI Toolbox. WHIM has much fewer fibers due to the lower spatial resolution of the template (see red circles). All methods except FiberField predict the visualized parameters per voxel instead of per fiber.

Next, we visualized the number of fibers in each voxel and their directions across a range of values for $\sigma^2$ for two subjects from the Human Connectome Project. The number of fibers is highly sensitive to the value of $\sigma^2$ (Fig. 8). There is not a substantial difference in the number of fibers between two subjects with comparable acquisition schemes.

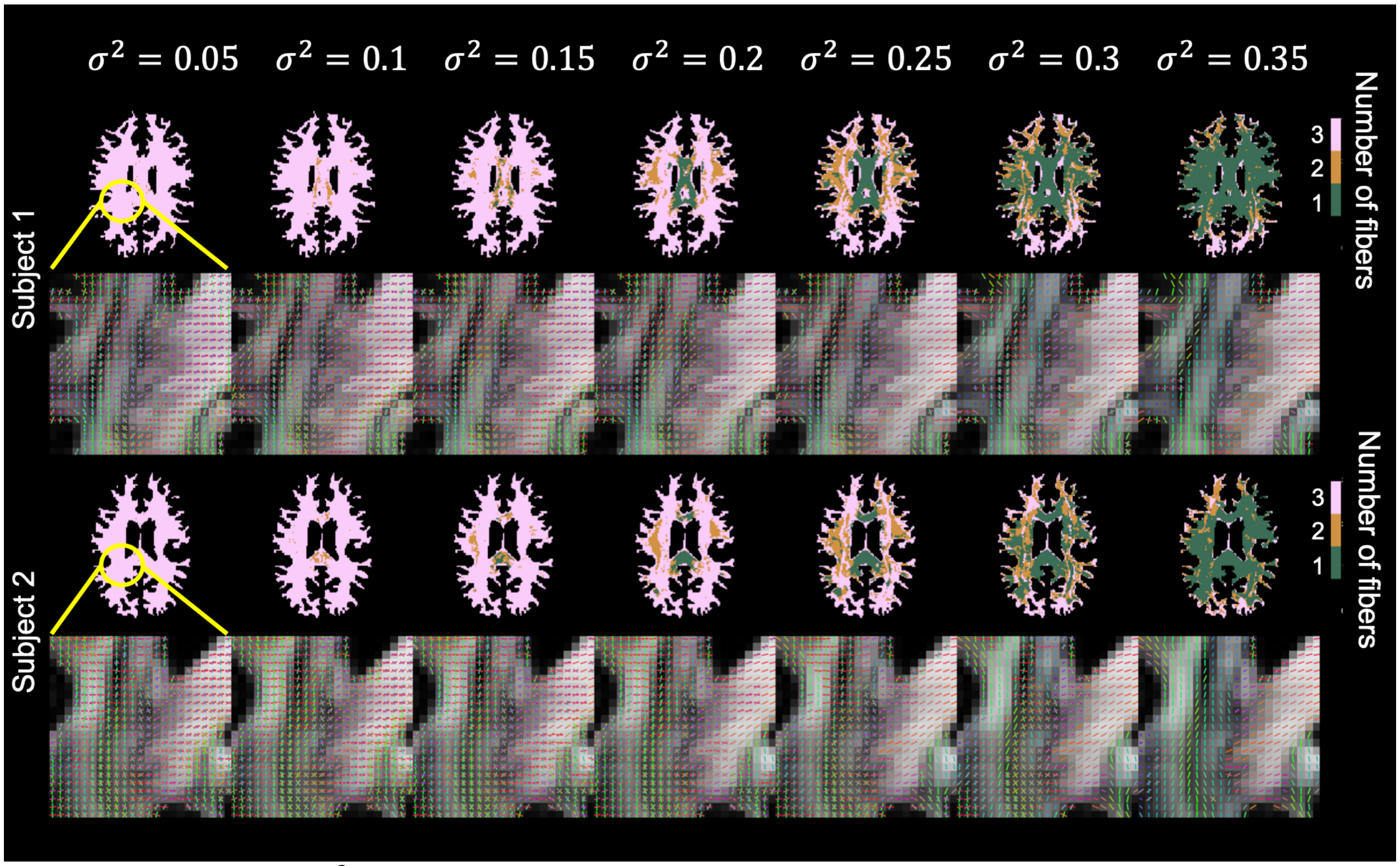

Figure 8. The parameter $\sigma^2$ highly affects the number of fibers found in each voxel and one can adjust it to account for different noise levels in different acquisitions and scanners. Increasing its value results in fewer fibers per voxel. There is not a major difference in the number of fibers found between two subjects using the same acquisition scheme along the axial slices viewed here at the same $\sigma^2$ value.

## 4. DISCUSSION

FiberField allows for mapping microstructural parameters onto fibers. While we focused on the Standard Model here, we could have mapped any microstructural model. Our framework could be adapted to allow mapping microstructural parameters onto individual fibers for other models such as NODDI (Zhang et al., 2012). FiberField requires fitting all alternative models before performing model selection. Simultaneous model optimization and model selection is not well-conditioned; the Bayesian information criterion assumes that the likelihood is already maximized.

We found that FiberField was more sensitive to fibers than MRtrix3’s fod2fixel. This could be because fod2fixel requires fitting FODs, typically using CSD. The constraints in CSD and multi-shell multi-tissue CSD smooth the resulting FOD and reduce spurious fibers (Jeurissen et al., 2014). However, the angular sensitivity of CSD can be reduced depending on the choice of maximum spherical harmonic order and constraint strength. For example, at a maximum spherical harmonic order of 6 or 8, CSD fails to resolve crossings less than about 40° angular separation (Tournier et al., 2007). FiberField was able to resolve fibers at lower angular resolution in simulation where the true number of fibers is known, depending on the value of $\sigma^2$. FiberField could support fixel-based analysis for fiber-level comparisons across a population, with the addition of microstructural parameters like diffusivities that are not available when using fixels generated from fod2fixel (Dhollander et al., 2021).

WHIM and FiberField are similar in that they fit several candidate models with different numbers of fibers and use the likelihood of each model to select between the models (Rafipoor et al., 2025). WHIM provides both fiber directions and microstructural metrics like diffusivities, similar to FiberField. We found that WHIM was more sensitive to fiber crossings at lower angular separations compared to FiberField, and it was more accurate in simulation after matching to ground truth, although the precision was somewhat lower, indicating that the matching removed erroneous fibers. WHIM uses a ball-and-stick model instead of a full Standard Model (though this could be modified), and WHIM typically requires a fixel template. When we ran one iteration of fitting with WHIM in simulation without a template, we found that the precision on fibers was lower than other methods. So, the simulation results for WHIM may be slightly overstated since matching the fibers to ground truth removed all of the nonexistent fibers. On the other hand, when we used a template for in vivo data with WHIM, we found that the lower spatial resolution of the fixel template meant that fewer fixels were identified when warped back to subject space. Therefore, WHIM’s results are most useful in template space instead of subject space. Additionally, FiberField fits individually on each subject and does not incorporate any group-level information or priors learned from a training set.

The value of $\sigma^2$ can be adjusted to account for different acquisition schemes or noise levels. We chose to use data from the Human Connectome Project as it is one of the most widely studied datasets, but this value could be adjusted for different datasets. We ran a parameter sweep that optimized balanced accuracy on the number of fibers in a small region of interest in both a single fiber region and a region with multiple crossings. This sweep resulted in $\sigma^2 = 0.28$, but this value may not necessarily be optimal or even directly comparable across other acquisitions with different noise characteristics. We found that the results were sensitive to the value of this parameter. For simulated data, we empirically chose $\sigma^2 = 0.2$, but the model was far more sensitive in simulation at lower values up to $\sigma^2 = 0.1$, indicating that some sort of *a priori* parameter sweep can vastly improve results. In fact, our best-case value of $\sigma^2 = 0.1$ showed similar or better performance to WHIM. For the best angular resolution in vivo, $\sigma^2$ should be the lowest value that still results in a single fiber per voxel in regions like the corpus callosum. We did not use an *a priori* optimization in simulation because we did not want to bias our results to simulations that were very similar to those we tested on. For prospective data, we could consider optimizing an acquisition for best fit, similar to Coelho et al.’s work for the Standard Model (2022).

We used a neural field as the optimizer for our models. Similar to Hendriks et al.’s neural fields for fitting CSD and Standard Model parameters, we found that this resulted in smooth parameter fields as the positional encoding biases the model to learn smooth representations (2025a, 2025b). Our model is different from Hendriks et al. in that it provides fiber-specific metrics instead of parameters that are constant throughout the voxel. Traditional Standard Model fitting from the SMI Toolbox fits each voxel independently, which may be a reason why we found smoother parameter fields (Coelho et al., 2022). All baselines we compared to do not provide fiber-level estimates of diffusivities, which FiberField does provide. One limitation of the neural field representation is the potential for multiple fibers to exchange identities during optimization, though we did not find that the model had difficulty converging.

The SMI Toolbox fits the scalar microstructural parameters using rotational invariants of the FOD before fitting the FOD (Novikov et al., 2018). FiberField performs a similar two-step optimization by fitting the FOD before fitting microstructural parameters. Compared to the SMI Toolbox, FiberField presented a bias toward larger extra-axonal volume fractions and diffusivities. This is likely because we chose a stick model for the FOD, and the spread present in the prolate tensor of the extra-axonal compartment better fit the data compared to the intra-axonal stick compartment. Typically, the Standard Model uses an unconstrained FOD represented by spherical harmonics. We found that using an unconstrained FOD per fiber resulted in ill-fitting parameters, likely because the model was overparameterized. Fitting the Standard Model using the SMI Toolbox resulted in higher intra-axonal fractions. Both results are biologically plausible, and there are degeneracies in fitting the Standard Model that result in multiple plausible and well-fit solutions (Jelescu et al., 2016). Using multi-dimensional diffusion acquisition schemes that probe non-linear diffusion trajectories can help resolve this degeneracy somewhat (Coelho et al., 2022), though these acquisitions are not as widespread as HARDI-style acquisitions.

# 5. CONCLUSION

We introduced FiberField, a method for fitting fiber-level microstructural parameters that uses a neural field and information theory to select the number of fibers in each voxel. Other published methods do not provide voxel-level estimates for diffusion parameters like intra-axonal diffusivity, which FiberField provides. In simulation, we can resolve crossing fibers at lower angular separations than comparable methods while maintaining high precision, and our microstructural parameter estimates are significantly more accurate. On diffusion MRI that has been acquired in vivo, we find more consistent parameter estimates in the intra-axonal volume compartment compared to traditional Standard Model fitting. FiberField demonstrates a framework for mapping microstructural properties onto a fiber-wise model.

# ACKNOWLEDGEMENTS

This work was funded by NIH 1R01NS136743-01A1, NIH 1R01EB017230, NIH P50HD103537 (VKC), and Office of the Director (OD) and National Cancer Institute (NCI), National Institutes of Health, grant number K99CA307870. Data were provided in part by the Human Connectome Project, WU-Minn Consortium (Principal Investigators: David Van Essen and Kamil Ugurbil; 1U54MH091657) funded by the 16 NIH Institutes and Centers that support the NIH Blueprint for Neuroscience Research; and by the McDonnell Center for Systems Neuroscience at Washington University. This work was supported by the Alzheimer’s Disease Sequencing Project Phenotype Harmonization Consortium (ADSP-PHC) that is funded by NIA (U24 AG074855, U01 AG068057 and R01 AG059716). We used generative AI to create code segments based on task descriptions, as well as to debug, edit, and autocomplete code. Additionally, generative AI technologies have been employed to assist in structuring sentences and performing grammatical checks. We take accountability for the review of all content generated by AI in this work.

## CRediT author statement

Adam M. Saunders: Conceptualization, Methodology, Software, Validation, Formal Analysis, Writing – Original Draft, Visualization, Gaurav Rudravaram: Conceptualization, Writing – Review & Editing, Elyssa M. McMaster: Writing – Review & Editing, Visualization, Michael E. Kim: Writing – Review & Editing, Trent Schwartz: Writing – Review & Editing, Yimeng Dou: Conceptualization, Methodology, Writing – Review & Editing, Lianrui Zuo: Conceptualization, Writing – Review & Editing, Adam W. Anderson: Writing – Review & Editing, Supervision, Funding Acquisition, Bennett A. Landman: Writing – Review & Editing, Supervision, Funding Acquisition

## Declaration of generative AI and AI-assisted technologies in the manuscript preparation processå

We used generative AI to create code segments based on task descriptions, as well as to debug, edit, and autocomplete code. Additionally, generative AI technologies have been employed to assist in structuring sentences and performing grammatical checks. We take accountability for the review of all content generated by AI in this work.